\documentclass{article}

\usepackage[T1]{fontenc}
\usepackage[tt=false,type1=true]{libertine}
\usepackage[varqu]{zi4}
\usepackage{amsmath,bm}
\usepackage[libertine]{newtxmath}

\usepackage[margin=1in,right=0.7in]{geometry}
\usepackage[parfill,skip=6pt]{parskip}

\usepackage{booktabs}
\usepackage{multirow}
\usepackage{caption}
\usepackage{graphicx}
\usepackage{xcolor}
\usepackage{float}

\usepackage{etoolbox}
\newtoggle{arxiv}
\toggletrue{arxiv}

\usepackage[style=numeric-comp,sorting=none,maxbibnames=10,minbibnames=1,giveninits=true,
            doi=true,url=false,isbn=false,eprint=true,texencoding=ascii,bibencoding=utf8]{biblatex}
\usepackage[colorlinks=true,linkcolor=blue,citecolor=blue,urlcolor=blue]{hyperref}
\usepackage[capitalise,noabbrev]{cleveref}

\iftoggle{arxiv}{\patchcmd{\quotation}{\listparindent 1.5em}{\listparindent 0pt}{}{}}{}

\usepackage{authblk}
\usepackage{orcidlink}

\title{cuNIBS: fast, feasible and reproducible TMS electric-field modeling for personalized coil
placement}
\author[1]{Sriman Achanta\,\orcidlink{0009-0006-4686-2652}}
\author[2]{Sergey N Makaroff\,\orcidlink{0000-0003-0478-8248}}
\author[3,4]{Ravi L Hadimani\thanks{Corresponding author: rhadimani@vcu.edu}\,\orcidlink{0000-0001-5939-556X}}
\affil[1]{Department of Computer Science, Virginia Commonwealth University, United States of America}
\affil[2]{Department of Mathematical Sciences, Worcester Polytechnic Institute, United States of America}
\affil[3]{Department of Mechanical and Nuclear Engineering, Virginia Commonwealth University, United States of America}
\affil[4]{Department of Biomedical Engineering, Virginia Commonwealth University, United States of America}
\date{}

\begin{document}

\maketitle

\begin{abstract}
\iftoggle{arxiv}{%
Personalized transcranial magnetic stimulation (TMS) needs the electric field of many coil
placements on each head, to optimize placement, set the dose and account for uncertain conductivities. Standard finite element method (FEM) solvers take seconds to minutes per
placement, so studies test few placements, use surrogates, and set the coil at a fixed offset from the scalp without checking that it fits. We present cuNIBS, an open GPU FEM
solver that builds the solver of each head model once and keeps it in GPU memory. Coils rest on the
scalp at a set clearance, checked against the casing surface, and a targeted search finds the best
placement at rest for a cortical target. Conductivity draws update the model without rebuilding
it. On 100 public head models, cuNIBS and SimNIBS fields differed 330 times less than the effect of mesh resolution. After 0.37 s of setup, each placement in a coil search
took 4.9 ms, 66 times faster than the pre-factorized SimNIBS solver. Placing the coil 4 mm out along
the scalp normal put its casing inside the head in two thirds of placements of coils shaped to the head. These overstated a bent coil's target field by a median of 27\%. The
targeted search returned a placement at rest in 28 ms. At equal clearance,
its placements gave a stronger target field than those of the SimNIBS flexible optimization in all
64 cases. The SimNIBS auxiliary dipole method erred by 16\% on the bent coil's target field. A
500-draw conductivity uncertainty analysis took 1.2 s. Results were bitwise reproducible.
Coil searches, per-subject uncertainty analyses and cohort studies can use the full FEM field
directly on one consumer GPU, with every planned placement one the coil can reach.
}{%
\textit{Objective.} Personalized transcranial magnetic stimulation (TMS) needs the electric field
of many coil placements on each head, to optimize placement, set the dose and account for uncertain conductivities. Standard finite element method (FEM) solvers take seconds to
minutes per placement, so studies test few placements, use surrogates, and set the coil at a fixed offset from the scalp without checking that it fits.

\textit{Approach.} We developed cuNIBS, an open GPU FEM solver that builds the solver of each head model once and keeps it in GPU memory. Coils rest on the
scalp at a set clearance, checked against the casing surface, and a targeted search finds the best
placement at rest for a cortical target. Conductivity draws update the model without rebuilding it.
We compared it with analytic solutions and SimNIBS on 100 public head models.

\textit{Main results.} cuNIBS and SimNIBS fields differed 330 times less than the effect of mesh resolution. After $0.37\,\mathrm{s}$ of setup, each
placement in a coil search took $4.9\,\mathrm{ms}$, 66 times faster than the pre-factorized SimNIBS
solver. Placing the coil $4\,\mathrm{mm}$ out along the scalp normal put its casing inside the head
in two thirds of placements of coils shaped to the head. These overstated a bent coil's target field by a median of $27\%$. The targeted search returned a placement at rest in $28\,\mathrm{ms}$. At equal
clearance, its placements gave a stronger target field than those of the SimNIBS flexible
optimization in all 64 cases. The SimNIBS auxiliary dipole method erred by $16\%$ on the bent
coil's target field. A 500-draw conductivity uncertainty analysis took $1.2\,\mathrm{s}$. Results
were bitwise reproducible.

\textit{Significance.} Coil searches, per-subject uncertainty analyses and cohort studies can use the
full FEM field directly on one consumer GPU, with every planned placement one the coil can reach.
}
\end{abstract}

\nottoggle{arxiv}{%
  \begin{center}\begin{minipage}{0.86\textwidth}\small
  \end{minipage}\end{center}
}{}

\section{Introduction}
\label{sec:intro}

Transcranial magnetic stimulation (TMS) is used to treat depression and other neurological and
psychiatric disorders \cite{lefaucheur2020guidelines} and to study cortical function. Its effect
depends on the electric field (E-field) induced in the cortex, which differs between heads with
anatomy such as the brain-scalp distance \cite{syeda2017anatomical}, and the field at the target is
associated with individual motor thresholds and with the response to intermittent theta burst
stimulation \cite{mittal2022neuroanatomy}. Subject-specific head models predict this field from a
structural MRI, usually by solving a tetrahedral model of the segmented head with the finite
element method (FEM) \cite{thielscher2015field, saturnino2019fem, gomez2020accuracy}. Researchers use
these predictions to choose where to place the coil, to compare coils and to set the dose across
subjects \cite{weise2020localize, numssen2021mapping, weise2023protocol, kim2026standardizing}.

Each of these uses needs the field of many coil placements on the same head. A field-guided coil
search evaluates candidate positions and orientations over the scalp above a target
\cite{gomez2021adm, lynch2022automated, worbs2025deformable}, an analysis of conductivity
uncertainty needs a solution for each sampled set of tissue conductivities
\cite{saturnino2019conductivity}, neuronavigation needs an update for every coil movement
\cite{cao2025fast, soto2026realtime}, and learned field predictors are trained on $10^4$ to $10^6$
FEM solutions \cite{xu2021deep, berger2025deep}. With standard pipelines this is costly: a recent
review reports 20 to 30 minutes per coil position for searches over several hundred candidate
positions \cite{dannhauer2024efield}, and a network-targeting pipeline thins its search grid to
reduce run time \cite{lynch2022automated}.

Several methods make repeated evaluation affordable by computing less than the full FEM solution.
Reduced-basis methods precompute field modes for one head \cite{stenroos2019realtime, daneshzand2021msp,
hasan2025realtime}, learned predictors map the head and coil directly to a field
\cite{yokota2019realtime, xu2021deep, li2022selfsupervised, ma2023invivo, moser2024realtime,
berger2025deep}, and pre-factorized solvers keep a factorization of the head's system for fast
updates \cite{cao2025fast, makaroff2023direct}. Each fixes something in a precomputation: the
output region, the tissue conductivities, or the heads and coils seen in training. The errors of
learned predictors are largest near the field maximum, where dosimetry is most sensitive
\cite{li2022selfsupervised, berger2025deep}. Reciprocity is different: for an objective linear in the
field, such as the mean field in a region of interest (ROI), a few solutions for the target give the
exact FEM objective of any coil placement \cite{gomez2021adm, wang2023acaadm}. The auxiliary dipole
method (ADM) searches this way. It replaces the coil by a fixed grid of auxiliary dipoles shared by
all orientations, which makes its search fast \cite{gomez2021adm}; Wang et al.\ note that this
grid suits flat or nearly flat coils \cite{wang2023acaadm}.

Most coil searches also share a placement model. Each candidate coil is set at a fixed distance along the
scalp normal under its center, $4\,\mathrm{mm}$ by default \cite{gomez2021adm, lynch2022automated}.
A coil casing is a rigid shape, so on a curved scalp a casing placed this way can intersect the
head, and the computed field then belongs to a placement no operator can make. The flexible
optimization of SimNIBS instead penalizes the overlap of a voxelized coil with the head and solves
the forward problem at every step \cite{worbs2025deformable}. Zhang et al.\ tilt and move each
candidate coil until it clears the scalp, which extends the search to double-cone coils at about
ten minutes per search \cite{zhang2025projection}. With neuronavigation an operator holds the coil to within about
$1\,\mathrm{mm}$ and $1^\circ$ of a planned placement \cite{dannhauer2024efield,
caulfield2022neuronavigation}, so the planned placement has to be one the coil can reach.

Tissue conductivities are uncertain as well. Saturnino et al.\ derived conductivity distributions
from measurements of fresh or living tissue and propagated them to the TMS field with a polynomial
chaos expansion built from 58 FEM solutions of one head \cite{saturnino2019conductivity}. Repeating such an
analysis for each subject of a study, at each target, multiplies that cost.

\begin{figure}[H]
  \centering
  \includegraphics{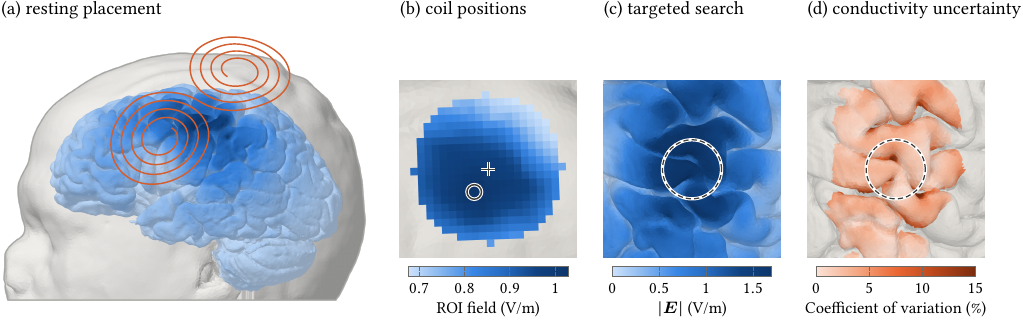}
  \caption{Coil placements and fields computed with cuNIBS on one head model for the MagVenture C-B70 at a
    $4\,\mathrm{mm}$ casing clearance. \textbf{(a)} The coil resting on the scalp over C3, with
    the cortex colored by field strength. \textbf{(b)} ROI field for 7608 resting
    placements around C3, each a full finite-element solution. Each square is a coil position,
    colored by its best value over 24 handle angles; the cross marks the target and the circle
    the best position. \textbf{(c)} Field strength under the placement returned by the targeted
    search. \textbf{(d)} Coefficient of variation of the field strength over 500 conductivity
    draws for the placement in (c), inside the stimulated volume (field at or above half its
    $99.9$th percentile); the rest of the cortex is gray. The dashed circle is the ROI.}
  \label{fig:hero}
\end{figure}

Here we present cuNIBS, an open GPU FEM solver that returns the full-volume field of a coil
placement fast enough to be used directly in each of these analyses (\cref{fig:hero}). It keeps the
first-order tetrahedral formulation of SimNIBS, builds the solver of each head model once and keeps
it in GPU memory, and returns the same bits whether a placement is solved alone or with others, so
a search or a cohort run can be repeated and checked exactly. It places each coil where its casing
rests on the scalp at a set clearance, and checks the clearance on the casing surface. It searches
only over placements at rest for the one that maximizes the field in a cortical target, and scores the placement it returns with the full coil model. It
samples conductivities by updating the model rather than rebuilding it. We verified cuNIBS against
analytic solutions and compared it with SimNIBS 4.6 on 100 public head models
\cite{achanta2026heads}. We checked every search result against forward FEM and compared the search
with the two placement searches of SimNIBS.

\section{Methods}
\label{sec:methods}

\subsection{Head models and field model}
\label{sec:methods:fem}

We used 100 head models built from the T1- and T2-weighted scans of the 100 Human Connectome Project
Young Adult subjects \cite{vanessen2013hcp} selected by Berger et al.\ \cite{berger2025dataset}. They
were segmented with CHARM 4.6 \cite{puonti2020charm} at default settings, apart from forcing the
qform orientation that the HCP scans need, and without manual correction. The models have $3.94$M
to $5.53$M tetrahedra (median $4.79$M) and are openly available \cite{achanta2026heads}. Each
tetrahedron carries one of nine tissue labels with an isotropic conductivity, the SimNIBS 4.6
default except in the uncertainty analysis (\cref{tab:conductivity}).

\begin{table}[H]
  \centering
  \caption{Tissue conductivities in $\mathrm{S/m}$: the default used in every analysis, and the range
    of the distribution sampled in the uncertainty analysis (\cref{sec:methods:uq}).}
  \vspace{10pt}
  \label{tab:conductivity}
  \small
  \begin{tabular}{@{}lll@{}}
    \toprule
    Tissue & Default & Sampled range \\
    \midrule
    White matter              & $0.126$ & $0.1$ to $0.4$ \\
    Gray matter               & $0.275$ & $0.1$ to $0.6$ \\
    Cerebrospinal fluid (CSF) & $1.654$ & $1.2$ to $1.8$ \\
    Scalp                     & $0.465$ & $0.2$ to $0.5$ \\
    Compact bone              & $0.008$ & $0.003$ to $0.012$ \\
    Spongy bone               & $0.025$ & $0.015$ to $0.040$ \\
    Blood                     & $0.6$   & fixed \\
    Eyes                      & $0.5$   & fixed \\
    Muscle                    & $0.16$  & fixed \\
    \bottomrule
  \end{tabular}
\end{table}

At TMS frequencies the head is a resistive volume conductor \cite{heller1992brain}. The induced
field is the sum of the primary field of the coil and a secondary field from charge that
accumulates where conductivity changes,
\begin{equation}
  \bm{E} = -\nabla v - \frac{\partial \bm{A}}{\partial t},
  \label{eq:efield}
\end{equation}
where $\bm{A}$ is the magnetic vector potential of the coil and $v$ the electric scalar potential.
Current is conserved and none leaves the head, so
\begin{equation}
  \nabla \cdot \left( \sigma \nabla v \right)
= - \nabla \cdot \left( \sigma \frac{\partial \bm{A}}{\partial t} \right)
  \quad \text{in } \Omega,
  \qquad
  \sigma \left( \nabla v + \frac{\partial \bm{A}}{\partial t} \right) \cdot \bm{n} = 0
  \quad \text{on } \partial\Omega .
  \label{eq:pde}
\end{equation}
We discretized $v$ with continuous piecewise-linear elements on the tetrahedral mesh, as SimNIBS
does \cite{saturnino2019fem}, so the computed field is constant within each tetrahedron. Coils are
the 25 validated magnetic-dipole models of Drakaki et al.\ \cite{drakaki2022coils}, each with the
surface mesh of its casing, and their primary field is evaluated at the mesh nodes by direct
summation over the dipoles. Appendix~\ref{app:solver} gives the discretization in full.

\subsection{Solving many placements on one head}
\label{sec:methods:solver}

\begin{figure}[H]
  \centering
  \includegraphics{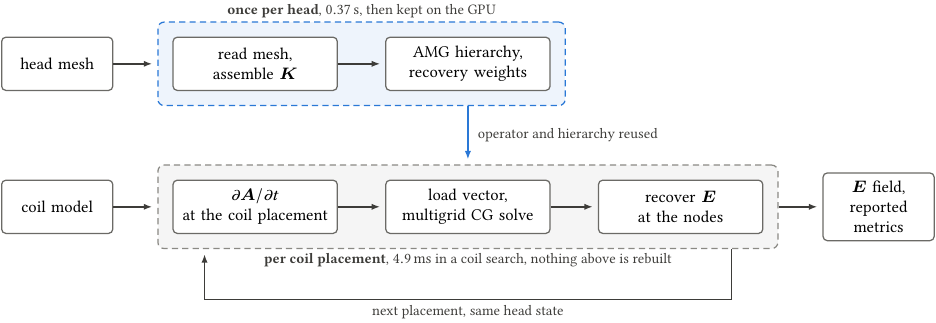}

  \caption{Work done once per head and once per coil placement in cuNIBS. The stiffness matrix,
  multigrid hierarchy and field-recovery weights depend only on the head model and stay in GPU
  memory; each placement evaluates the coil field, solves and recovers the field. Times are for a
  $4.8$M-element head on an RTX 5070 Ti.}
  \label{fig:pipeline}
\end{figure}

The discretized head model (the stiffness matrix), the map from the coil field to the right-hand
side of the system (the load vector), the preconditioner that speeds the iterative solution and the
field-recovery weights depend only on the head model. cuNIBS builds them once per head and keeps
them in GPU memory (\cref{fig:pipeline}). A coil placement then evaluates the primary field at the
nodes, forms the load vector, solves and recovers the field. The system is solved by the conjugate
gradient (CG) method, preconditioned by one cycle of smoothed-aggregation algebraic multigrid
\cite{vanek1996amg}, a preconditioner whose cost grows in proportion to the mesh size. The
multigrid cycle runs in half precision and the CG work vectors are stored in single precision, while
the solution and the convergence test use double precision. Iteration stops when the residual falls
below $10^{-5}$ of the load, at which the field differs from a fully converged one by
$3.2\times10^{-6}$. Up to eight placements are solved together, which costs less per placement, and
a placement returns the same bits whether it is solved alone or with others.
Appendix~\ref{app:solver} describes the preconditioner and the use of reduced precision.

Reported fields use harmonic-constrained field recovery \cite{achanta2026recovery}, which fits the
potential separately within each tissue at every node so that the field keeps distinct values on the
two sides of a tissue boundary. Its weights are built once per head. The element field, which is
constant in each tetrahedron and is what SimNIBS writes, is returned on request.

\subsection{Resting placement}
\label{sec:methods:placement}

\begin{figure}[H]
  \centering
  \includegraphics{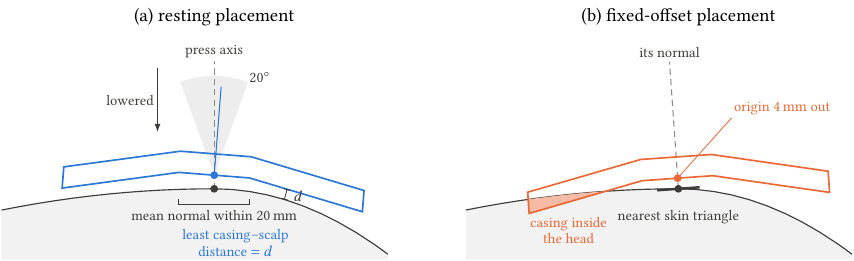}
  \caption{Two ways of placing a coil at a scalp site, shown in section and not to scale. \textbf{(a)}
    Resting placement: the coil is lowered along the mean scalp normal within $20\,\mathrm{mm}$
    of the site (the press axis) and tilted, within $20^\circ$ of that axis, until its casing
    rests at the clearance $d$ from the scalp. \textbf{(b)} Fixed-offset placement: the coil
    center is set $4\,\mathrm{mm}$ out along the normal of the nearest scalp triangle, and the
    casing is not checked; the orange fill is the part of the casing inside the head.}
  \label{fig:rest}
\end{figure}

A coil placement is the position of the coil on the scalp, the angle of its handle and its tilt. To
keep every placement physically attainable, cuNIBS places the coil where its casing rests on the
scalp. A placement names a scalp site, a handle angle and a clearance $d$ between casing and scalp
(\cref{fig:rest}). The clearance stands for whatever lies between casing and scalp, such as hair or
an EEG cap. The handle angle is measured from the midsagittal line: $0^\circ$ points the
handle posteriorly and positive angles turn it toward the stimulated hemisphere. The press axis is
the line through the site along the mean scalp normal within $20\,\mathrm{mm}$. The coil center is
held on this axis, and the coil is lowered along it until its casing lies $d$ from the scalp. A
coil lowered this way at any tilt is at rest: its casing lies $d$ from the scalp and nowhere closer.
The resting placement of a site is the tilt, within $20^\circ$ of the press axis, at which the coil
sits lowest, which is where a coil pressed against the head along that axis settles. A flat coil
then rests on its rim and a bent coil on its wings. The height of a tilted coil is
read from a precomputed map of the scalp. Because the casing is sampled at points, every resting
placement is then checked on the casing triangles, and one that falls short of $d$ is moved out
until it clears. A placement given directly as a matrix is checked the same way.
Appendix~\ref{app:placement} gives the construction.

For comparison, a fixed-offset placement puts the coil center $4\,\mathrm{mm}$ out along the outward
normal of the scalp triangle nearest the site, with no tilt and no check of the casing. The normal
is smoothed by two passes of averaging over neighboring triangles. This is the placement model of
most coil searches \cite{gomez2021adm}. SimNIBS places a single simulation given by coil center,
handle direction and distance in the same way, along a smoothed scalp normal and with no check of
the casing.

\subsection{Targeted placement search}
\label{sec:methods:search}

The targeted search finds the placement at rest that maximizes the field in a cortical target. The
target is a region of interest (ROI): the gray-matter tetrahedra whose barycenters lie within
$10\,\mathrm{mm}$ of a point $20\,\mathrm{mm}$ below the scalp at the target electrode, along the
inward normal. The objective is the volume-weighted mean field in the ROI $R$ along a direction
$\hat{\bm{e}}$,
\begin{equation}
J = \sum_{e \in R} \alpha_e \, \hat{\bm{e}} \cdot \bm{E}_e,
  \qquad \alpha_e = V_e \Big/ \sum_{e' \in R} V_{e'} ,
  \label{eq:functional}
\end{equation}
where $V_e$ is the volume of tetrahedron $e$. For a direction-free objective we solved for the three
Cartesian directions together and maximized the magnitude of the mean field vector, as Gomez et al.\
did \cite{gomez2021adm}; all reported results use this form. We call this magnitude the ROI
field.

Reciprocity makes this objective cheap to evaluate for many placements. One adjoint solution per
direction, computed once per target with the same solver, gives a field $\bm{Q}$ outside the head.
The objective of any coil placement is then a sum over the coil's dipoles,
\begin{equation}
J = \frac{\mathrm{d}I}{\mathrm{d}t} \sum_j \bm{m}_j \cdot \bm{Q}(\bm{s}_j),
  \label{eq:reciprocity}
\end{equation}
for dipole moments $\bm{m}_j$ at positions $\bm{s}_j$ and current slope $\mathrm{d}I/\mathrm{d}t$.
cuNIBS evaluates $\bm{Q}$ at the coil's own dipoles with a hierarchical summation over the mesh
nodes \cite{barnes1986hierarchical}.

The search ranges over placements at rest only, at any tilt up to $20^\circ$, so it cannot return a
placement whose casing enters the head. A candidate is the coil position in the plane across the press axis above the target, the
handle angle and two tilts; the height is set by lowering the coil until it rests. The
objective has several local maxima over these five parameters. The search therefore uses a
covariance matrix adaptation evolution strategy \cite{hansen2001completely}, a derivative-free
optimizer that samples candidates around its current estimate and narrows the sampling as they
improve. Twelve runs start from evenly spaced handle angles. While the runs search, the coil is represented by 64
equivalent dipoles fitted to its field in the head \cite{stenroos2019realtime}. The best placements
are then checked for clearance and scored at the coil's own dipoles, and the highest score is
returned. The candidates are drawn from a fixed random seed, so a search returns the same placement
each time. Appendix~\ref{app:placement} gives the parameters and stopping rules.

The ADM evaluates the same reciprocity objective but resamples the coil onto a
$17 \times 17 \times 2$ grid of auxiliary dipoles shared by all orientations \cite{gomez2021adm}, so
the two methods differ in whether the coil is approximated.

\subsection{Conductivity sampling}
\label{sec:methods:uq}

Each tissue conductivity was an independent random variable with the distribution that Saturnino et
al.\ derived from measurements of fresh or living tissue \cite{saturnino2019conductivity}: a beta
distribution with both shape parameters $3$, scaled to the range in \cref{tab:conductivity}. We
call these distributions the prior.
Blood, eyes and muscle, which their model does not include, kept their default conductivities.

The stiffness matrix and load vector are sums of per-tissue terms weighted by the tissue
conductivities,
\begin{equation}
  \bm{K}(\sigma) = \bm{K}_{\mathrm{base}} + \sum_t \sigma_t \bm{K}_t,
  \qquad
  \bm{b}(\sigma) = \bm{b}_{\mathrm{base}} + \sum_t \sigma_t \bm{b}_t ,
  \label{eq:affine}
\end{equation}
where $\bm{K}_t$ is the contribution of tissue $t$ at unit conductivity. cuNIBS stores the terms
once, and a draw only changes the weights; no matrix is assembled for a draw. The multigrid
hierarchy built at the mean of the prior preconditions every draw, and a draw that does not reach
the tolerance with it is solved again with a hierarchy of its own. Each draw starts from its best
approximation in a small basis of solutions at the prior mean, computed once per placement.

The sensitivity of a reported quantity to a tissue is given by two Sobol indices. The first-order
index is the share of the quantity's variance explained by that tissue's conductivity alone, and the
total index adds the tissue's interactions with the other tissues. We computed both from a
polynomial chaos expansion, a polynomial in the tissue conductivities fitted to the same draws
\cite{sudret2008global}. Saturnino et al.\ built an expansion of this kind from their FEM solutions
\cite{saturnino2019conductivity}. The $95\%$ intervals come from resampling the draws.
Appendix~\ref{app:uq} gives the basis and the expansion.

\subsection{Reported quantities}
\label{sec:methods:quantities}

All quantities were computed in gray matter. The peak field is the largest field strength over
gray-matter tetrahedra after recovered nodal fields are mapped back to the tetrahedra. Focality is
the volume with field at or above half the volume-weighted $99.9$th percentile, and the center of
gravity is the centroid of that volume, weighted by field strength and tetrahedron volume. We
report two ROI quantities. The ROI field (\cref{sec:methods:search}) is linear in the field, which
the reciprocity search requires, and is used in the placement analyses. The ROI mean is the
volume-weighted mean of the field strength and is used in the agreement and uncertainty analyses.
Two fields on the same tetrahedra are compared by the relative difference measure (RDM) of Meijs et al.\
\cite{meijs1989eeg}, the volume-weighted norm of the difference of the two fields after each is
scaled to unit norm, which is zero for fields of the same pattern.

\subsection{Study design}
\label{sec:methods:design}

Analyses ran at four 10-10 targets, C3, F3, P3 and T7, read from the EEG cap stored with each head
model. They are motor, frontal, parietal and temporal sites of the left hemisphere, and a resting
coil tilts most at T7. Analyses that needed many solutions per head used 8 subjects spaced evenly
through the cohort's list of identifiers (\cref{tab:design}). Unless stated otherwise, placements used the MagVenture C-B70 coil at its
resting placement with a $4\,\mathrm{mm}$ clearance, the handle $45^\circ$ from posterior, and
$\mathrm{d}I/\mathrm{d}t = 1\times10^{6}\,\mathrm{A/s}$. Mesh-size effects were measured on one
subject remeshed at eight resolutions from $1.71$M to $21.2$M tetrahedra, with a standard mesh of
$4.83$M, the coil placement fixed across meshes and the cost timed at C3. Single-subject analyses
use the cohort head model of the same subject, with $4.80$M tetrahedra, which we call the reference
head.

\begin{table}[H]
  \centering
  \caption{Subjects, targets and cases of each analysis. Candidates are coil placements; draws are
    conductivity samples.}
  \vspace{10pt}
  \label{tab:design}
  \small
  \begin{tabular}{@{}llll@{}}
    \toprule
    Analysis & Subjects & Targets & Candidates or draws \\
    \midrule
    Agreement with SimNIBS               & 100 & 4  & 1 placement \\
    Resting and fixed-offset placement   & 100 & 4  & 25 coils, 2 placements \\
    Clearance                            & 100 & 4  & 3 coils, 6 clearances \\
    Recorded placements                  & 1   & M1 & 199 pulses, 3 placements \\
    Targeted search                      & 8   & 4  & 3 coils, 588 grid placements \\
    SimNIBS flexible optimization        & 8   & 4  & 2 coils, 2 goals \\
    Comparison with the ADM              & 8   & 4  & 2 coils, 540 candidates \\
    Conductivity uncertainty             & 100 & 4  & 500 draws \\
    Mesh resolution                      & 1   & 4  & 8 resolutions \\
    \bottomrule
  \end{tabular}
\end{table}

\subsection{Agreement with SimNIBS}
\label{sec:methods:agreement}

To test whether cuNIBS reproduces the established solver, we compared it with SimNIBS 4.6
\cite{saturnino2019fem, saturnino2019simnibs} on all 400 subject-target pairs, using the element
fields of both codes without recovery. Before the fields were differenced, the coil dipoles,
conductivities, coil placements, element order and ROIs of the two codes were checked to agree
exactly. As a reference with a known answer, we used the closed-form field in a layered spherical
conductor \cite{heller1992brain} (Appendix~\ref{app:solver}). To place the
difference between codes on a scale readers know, we compared it with the change from the finest to
the standard mesh of the resolution ladder, the change made by field recovery, and the spread due to
conductivity uncertainty.

To test reproducibility, we solved the same placements again in the same process, in a new process,
in batches of one to eight and at each position in a batch, and compared the fields bit for bit. We
also compared the fields computed on three GPU models.

\subsection{Computational cost}
\label{sec:methods:cost}

We timed the tasks a user runs on the reference head: one placement on a new head, further
placements one at a time and in a coil search, a targeted search and a conductivity draw. Reported
times are medians. Times start from a finished head model; segmentation and
meshing take hours with current tools \cite{dannhauer2024efield} and are the same for both codes.
cuNIBS ran on an NVIDIA RTX 5070 Ti and SimNIBS on the 16-core CPU of the same workstation, in its
fastest configuration for each task, including the pre-factorized solver of Cao et al.\
\cite{cao2025fast}, which SimNIBS 4.6 ships as OnlineFEM. Appendix~\ref{app:cost} lists the
hardware, software and configurations.

\subsection{Resting and fixed-offset placement}
\label{sec:methods:rest-eval}

To test whether fixed-offset placements are attainable, we placed each of the 25 database coils at
each of the four sites on all 100 heads both ways. We measured how far the casing of each
fixed-offset placement entered the scalp, as the distance the coil must move out along its own axis
to clear it, and call this the penetration depth. We call a coil shaped to the head when its dipole moments tilt away from the coil axis;
in the 17 flat coils every moment is parallel to it. For the C-B70 and the D70, we also solved each
fixed-offset placement whose casing entered the scalp and compared its ROI field with that of
the resting placement at the same site.

To measure how the field depends on the clearance, we rested the D70, the C-B70 and the MagStim DCC
at clearances of 0 to $10\,\mathrm{mm}$ in $2\,\mathrm{mm}$ steps at every site of every head. We
report the change of the ROI field per millimeter between 2 and $6\,\mathrm{mm}$.

To compare resting placements with placements an operator held under neuronavigation, we used the
coil placements recorded in the motor-mapping dataset of Weise et al.\ \cite{weise2023protocol}.
The dataset holds 993 pulses of a MagVenture MCF-B65 coil over the primary motor cortex of one
subject. We used every fifth, since consecutive pulses are near repeats. Its protocol varies the coil position and orientation
between pulses by design. For each pulse we solved three placements at the recorded site and handle
angle, all at a clearance of $4\,\mathrm{mm}$: the recorded orientation, the resting placement, and
an untilted placement with the coil axis along the scalp normal.

\subsection{Targeted search}
\label{sec:methods:search-eval}

To test whether the search returns the best attainable placement, we ran it on 8 subjects at the
four targets for three coils, 96 cases in all. The coils were a flat figure-8 (MagStim D70), a bent
figure-8 (MagVenture C-B70) and a double cone (MagStim DCC). We scored each returned placement with a forward
solution at a tolerance of $10^{-8}$ and compared it with five alternatives. The first was the
placement a study would use without a search: the resting placement over the target electrode with
the handle at $45^\circ$. The second was the best of a grid of 588 untilted placements at rest (49
positions on a $5\,\mathrm{mm}$ raster within $20\,\mathrm{mm}$ of the target, at 12 handle
angles). The third was a search with eight times the candidates that scores every candidate at the
coil's own dipoles. The fourth was the search repeated from four other random seeds. The fifth was
the ROI field maximized over fixed-offset placements.

To compare the search with the flexible optimization of SimNIBS \cite{worbs2025deformable}, both
codes searched for the placement that maximizes the ROI field at a $4\,\mathrm{mm}$ clearance. The
comparison used the C-B70 and the D70 on the same 8 subjects and four targets. SimNIBS ran at its default settings,
once for the ROI field and once for its own default, the ROI mean. It keeps the coil off the head
by a penalty on the overlap of a voxelized casing with the scalp, which does not hold the set
distance exactly. We scored every returned placement with one forward solution and measured its
clearance on the casing triangles. Because the field depends on the clearance, we then repeated the
cuNIBS search at the clearance each SimNIBS placement reached, so that both placements sit at the
same distance from the scalp.

To compare the search's scoring with the ADM, we scored both against forward solutions at the
fixed-offset candidates that the SimNIBS ADM generates, for the C-B70 and the D70. There are 540
for each of the same 32 subject-target pairs (45 positions within $20\,\mathrm{mm}$ of the target
at $30^\circ$ steps). To separate the coil approximation from the FEM solution, we repeated the
cuNIBS scoring with the coil replaced by the ADM's auxiliary grid.

\subsection{Conductivity uncertainty in the cohort}
\label{sec:methods:uq-eval}

To measure how much conductivity uncertainty changes the reported field, we drew 500 conductivity
sets with a fixed random seed and solved them for each of the 400 subject-target pairs. For each
pair we summarize the spread of a quantity over the draws by its coefficient of variation, the
standard deviation divided by the mean, which is unitless and does not depend on the stimulator
output. We report it for the $99.9$th percentile, the ROI mean and the focality, with the Sobol
indices of each tissue and the spread of the center of gravity. Cohort medians of the indices carry
$95\%$ intervals from resampling the 500 sets, which the pairs share. To set the uncertainty against
the differences between subjects, we computed at each target its share of the variance of a
quantity over the cohort. The share is the mean variance over the draws of a pair, divided by its
sum with the variance of the pair means across subjects. Saturnino et al.\ report the $98$th percentile on the
mid-gray-matter surface \cite{saturnino2019conductivity}; for comparison we recorded that
percentile over the gray-matter volume.

\section{Results}
\label{sec:results}

\begin{figure}[H]
  \centering
  \includegraphics{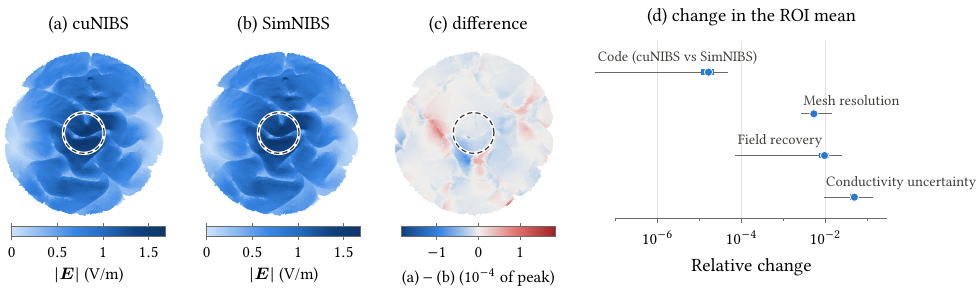}
  \caption{Agreement between cuNIBS and SimNIBS 4.6. \textbf{(a)} cuNIBS and \textbf{(b)} SimNIBS field
    strength on the cortex around the ROI for one subject at C3, viewed along the coil axis, and
    \textbf{(c)} their difference in units of $10^{-4}$ of the peak. The dashed circle is the
    ROI. \textbf{(d)} Relative change in the ROI mean from four sources: the code (400
    subject-target pairs), mesh resolution (finest against standard mesh, four targets), field
    recovery (400 pairs) and conductivity uncertainty (coefficient of variation over 500 draws,
    400 pairs). Dots are medians, thick lines interquartile ranges and thin lines ranges.}
  \label{fig:agreement}
\end{figure}

\subsection{Agreement with SimNIBS}
\label{sec:results:agreement}

cuNIBS reproduced the SimNIBS field. Over the 400 subject-target pairs, the gray-matter fields of the
two codes differed by a median RDM of $1.4\times10^{-4}$ and their ROI means by a median of
$0.0016\%$ (\cref{fig:agreement}). This difference is 330 times smaller than the change in the ROI
mean from the finest to the standard mesh of the same head, and 3000 times smaller than the spread
due to conductivity uncertainty. In the layered sphere, where the exact field is known, the two
codes had the same $1.3\%$ error on the finest mesh and converged at the same first-order rate
(Appendix~\ref{app:solver}). These comparisons use the element fields of both codes. Recovering one
value per node with the rule SimNIBS applies to the whole mesh moved the cuNIBS field a median RDM
of $0.14$ from the SimNIBS element field, a difference that comes from the recovery rule
\cite{achanta2026recovery}.

Results were bitwise reproducible: a placement returned the same bits when solved again, in a batch
of any width from one to eight, at any position in a batch and in a new process. A search or a
cohort run therefore returns the same numbers each time on the same GPU model, however its
placements are grouped. Fields computed on three GPU models differed by at most $0.007\%$
of the peak, and all 408 solutions over the cohort and the resolution ladder converged
(Appendices~\ref{app:solver} and~\ref{app:cost}).

\subsection{Computational cost}
\label{sec:results:cost}

Once a head was set up, each further placement in a coil search took $4.9\,\mathrm{ms}$, including
field recovery and the field strength in every tetrahedron (\cref{tab:workflow}). This is 66 times
faster than the pre-factorized SimNIBS solver and about 1900 times faster than a standard SimNIBS
placement. A new head reached its first full-volume field in $0.51\,\mathrm{s}$, against
$27\,\mathrm{s}$ for standard SimNIBS. Most of a standard SimNIBS placement is spent outside the
linear solve, on evaluating the coil field, assembling the load and recovering nodal values. cuNIBS
prepares the operators for these steps once per head. A cohort run that read each head from disk,
set it up and solved its four targets processed $67\,000$ subject-target pairs per hour on one GPU
(Appendix~\ref{app:cost}).

\begin{table}[H]
  \centering
  \captionsetup{format=plain,justification=justified,singlelinecheck=false}
  \caption{Time for the tasks of a coil-placement or uncertainty study on the $4.80$M-element reference
    head. cuNIBS ran on an RTX 5070 Ti, and SimNIBS 4.6 in its fastest configuration on the
    16-core Ryzen 9 9950X3D of the same workstation. Every placement returns the field strength
    in every tetrahedron. The pre-factorized solver is that of Cao et al.\ \cite{cao2025fast},
    which takes one placement per call.}
  \vspace{10pt}
  \label{tab:workflow}
  \small
  \begin{tabular}{@{}llll@{}}
    \toprule
    Task & cuNIBS & SimNIBS, standard & SimNIBS, pre-factorized \\
    \midrule
    First field on a new head            & $0.51\,\mathrm{s}$  & $27\,\mathrm{s}$  & $63\,\mathrm{s}$ \\
    Further placement, one at a time     & $17\,\mathrm{ms}$   & $9.1\,\mathrm{s}$ & $0.32\,\mathrm{s}$ \\
    Further placement in a coil search   & $4.9\,\mathrm{ms}$  & $9.1\,\mathrm{s}$ & $0.32\,\mathrm{s}$ \\
    Targeted search for one target       & $28\,\mathrm{ms}$   & $420\,\mathrm{s}$\rlap{$^{a}$} & -- \\
    Conductivity draw                    & $2.3\,\mathrm{ms}$  & $14\,\mathrm{s}$  & $23\,\mathrm{s}$\rlap{$^{b}$} \\
    \quad 500-draw uncertainty analysis  & $1.2\,\mathrm{s}$   & $2.0\,\mathrm{h}$\rlap{$^{c}$} & $3.2\,\mathrm{h}$\rlap{$^{c}$} \\
    \bottomrule
  \end{tabular}

  \vspace{4pt}
  \begin{minipage}{\linewidth}
    \footnotesize\raggedright
    $^{a}$The SimNIBS ADM search on one subject at C3 with the C-B70, on 16 cores of an AMD EPYC
    9534 cluster node.
    $^{b}$Refactorized for each draw, since the factorization fixes the conductivities.
    $^{c}$Projected as 500 times the time per draw; not measured. The polynomial chaos analysis of
    Saturnino et al.\ needs 58 solutions, about $14\,\mathrm{min}$ at the standard time per draw
    \cite{saturnino2019conductivity}.
  \end{minipage}
\end{table}

Solving placements together made each one $3.4$ times cheaper than solving it alone, and the cost
per placement grew in proportion to mesh size. Appendix~\ref{app:cost} gives the stage costs, cost
against accuracy, scaling with mesh size and timings on data-center GPUs.

At these costs, each candidate in a coil search and each draw in an uncertainty analysis can be a
full forward solution, which the following analyses use.

\subsection{Resting and fixed-offset placement}
\label{sec:results:placement}

\begin{figure}[H]
  \centering
  \includegraphics{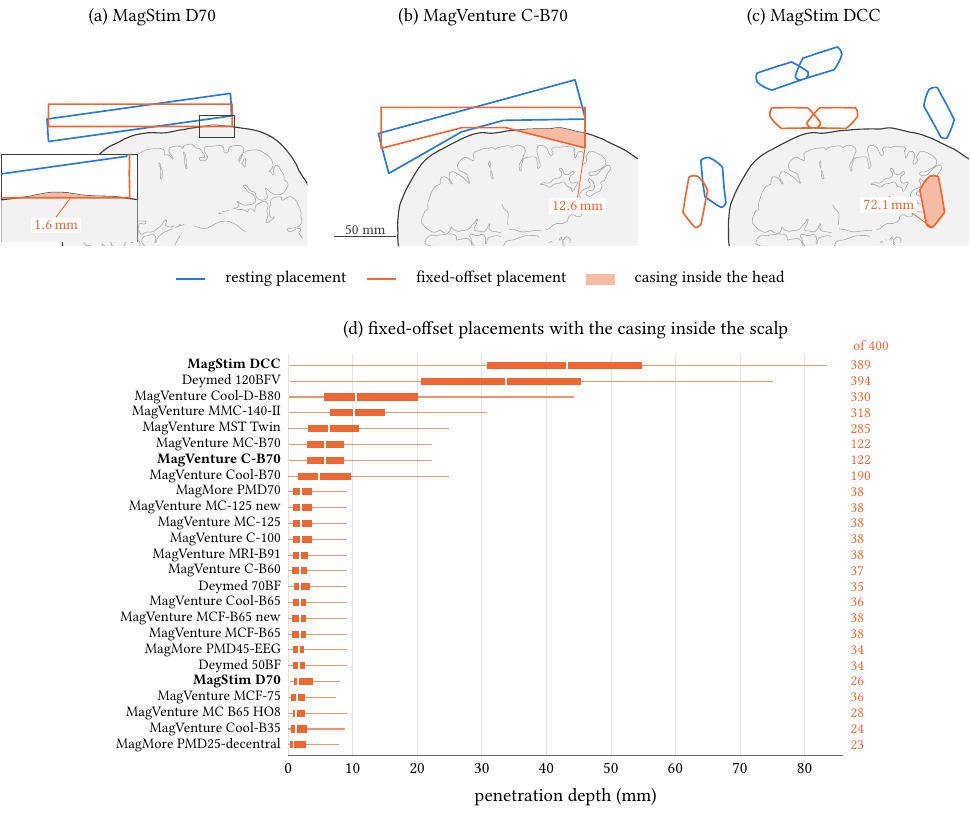}
  \caption{Fixed-offset placements that put the coil casing inside the head. \textbf{(a--c)} Sections
    through one head at C3 for a flat figure-8, a bent figure-8 and a double-cone coil. Blue
    outlines are the casing at the resting placement and orange outlines the casing at the
    fixed-offset placement, filled where it is inside the head and labeled with its penetration
    depth. The inset in (a) is enlarged four times. \textbf{(d)} Penetration depth of the
    fixed-offset placements that entered the scalp, for each of the 25 coils over 100 heads at
    four sites. Bars span the quartiles, thin lines the range and white ticks mark the median;
    the numbers at the right count those placements out of 400.}
  \label{fig:rigid}
\end{figure}

Fixed-offset placement, the placement model of most coil searches, put the casing of every one
of the 25 coils inside the scalp in at least one head (\cref{fig:rigid}). The rate depended on coil
shape. The eight coils shaped to the head entered the scalp at 2150 of their 3200 placements, and
each of the 17 flat coils at 23 to 38 of 400. In all, 2729 of the 10\,000 coil-site combinations
had the casing inside the scalp. The three bent B70 coils entered by a median of 4.8 to $5.7\,\mathrm{mm}$ and the
MagStim DCC by $43\,\mathrm{mm}$, many times the $1\,\mathrm{mm}$ to which neuronavigation holds a
coil \cite{dannhauer2024efield}.

Placements inside the head also overstate the field the coil can deliver. The C-B70 casing entered
the scalp at 122 sites. At every one, the ROI field of the fixed-offset placement exceeded that of
the resting placement at the same site, by a median of $27\%$ and up to $77\%$. The excess grew
with the penetration depth, from a median of $8.5\%$ at depths up to $1.3\,\mathrm{mm}$ to $43\%$
beyond $10\,\mathrm{mm}$ (Appendix~\ref{app:placement}). For the flat D70, the ROI field changed by
a median of $1.1\%$ at its 26 sites.

Resting placements differed little from fixed-offset placements where those cleared the scalp. The
C-B70 rested at a median tilt of $2.4^\circ$ from the press axis, and the coils shaped to the head
at up to $17.8^\circ$. Where the fixed-offset casing cleared the scalp, the ROI field of the C-B70
differed from that of the resting placement by a median of $0.2\%$. It was up to $18\%$ higher
where the fixed-offset casing stopped short of the scalp by less than the $4\,\mathrm{mm}$ set.
Appendix~\ref{app:placement} gives the depths by coil and the cost of a resting placement.

The field at the target fell steadily as the clearance grew. Between 2 and $6\,\mathrm{mm}$ the ROI
field fell by a median of $4.0\%$ per millimeter for the D70, $4.7\%$ for the C-B70 and $4.1\%$ for
the double cone.

Placements an operator held were tilted more than resting ones, and the tilt changed the field. In
the recorded motor-mapping session, whose protocol varies the orientation between pulses, the coil
was tilted by a median of $9.3^\circ$ from the scalp normal, against $1.9^\circ$ for the resting
placement at the same sites. The recorded orientation changed the ROI field by a median of $3.4\%$
from the resting placement, and by more than $11\%$ in a tenth of the pulses. For this flat coil
the resting and the untilted placement differed by a median of $0.3\%$, so the field depended far
more on the tilt that was held than on the placement model.

\subsection{Targeted search}
\label{sec:results:search}

The targeted search returned a placement clear of the scalp in all 96 cases, in a median of
$28\,\mathrm{ms}$ for the C-B70. It raised the ROI field in every case over the placement a study
would use without a search, the resting placement above the target with the handle at $45^\circ$.
The median gain was $3.1\%$ for the D70, $4.1\%$ for the C-B70 and $49\%$ for the double cone. On
the reference head at C3, the search tilted the C-B70 by $3.5^\circ$ and gained $18\%$
(\cref{fig:hero}). Its score
matched forward FEM to within $0.004\%$ of the ROI field, hundreds of times less than what the
search gains over a grid of placements. On the grid of 588 placements per case it chose the same
placement as forward FEM in all 96 cases (Appendix~\ref{app:placement}).

Searching over tilt and continuous position found better placements than the grid of untilted
ones. Its placements exceeded the best grid placement by a median of $1.4\%$ for the
figure-8 coils and $18\%$ for the double cone, at a median tilt of $3.0$ to $6.6^\circ$. The result
depended little on the search settings. A search with eight times the candidates improved on it by a
median of $0.005\%$ and at most $0.04\%$. Of the 480 searches from different random seeds, none fell
more than $0.08\%$ short of the best (\cref{tab:search}).

A search over fixed-offset placements returned placements the coil cannot reach. The ROI field
maximized over them belonged to a placement inside the scalp in 57 of the 96 cases: 9 of 32 for the
D70, 16 for the C-B70 and all 32 for the double cone. For the double cone it reported a ROI field a
median of $1.6$ times the best attainable at rest.

At equal clearance, the targeted search found stronger placements than the flexible optimization
of SimNIBS. SimNIBS returned a placement clear of the scalp in all 64 cases, but closer than the
$4\,\mathrm{mm}$ that was set: its median clearance was $3.3\,\mathrm{mm}$ ($2.7$ to
$4.0\,\mathrm{mm}$). At that smaller clearance its ROI field was a median of $2.4\%$ above that of
the targeted search at $4\,\mathrm{mm}$, about what the smaller clearance alone gives. With the
targeted search repeated at the clearance each SimNIBS placement reached, its ROI field was the
higher one in all 64 cases, by a median of $1.1\%$ for the C-B70 and $0.4\%$ for the D70. When
SimNIBS maximized its default goal, the ROI mean, the targeted search was higher on that quantity
in 45 of the 64 cases and at most $3.5\%$ lower in the others. A SimNIBS search took a median of
$8.4\,\mathrm{min}$ on 16 cores, against $28\,\mathrm{ms}$ for the targeted search.

The ADM's accuracy depended on the coil (\cref{tab:adm-crosscode}). We scored it against forward
solutions at the 540 candidates SimNIBS generates for each subject-target pair. For the flat D70 it
had a median error of $1.4\%$ and selected the best candidate in all 32 pairs. For the bent C-B70
it overestimated the ROI field at nearly every candidate, by a median of $13$ to $16\%$ in each
pair and by $22$ to $53\%$ at the worst candidate of a pair. The error thus changed from candidate
to candidate and reordered them. The ADM selected the best C-B70 candidate in 3 of the 32 pairs,
and its selected candidate gave up a median of $1.8\%$ and up to $26\%$ of the attainable ROI
field. Its error was the same over the candidates whose casing cleared the scalp.

The cuNIBS score selected the best candidate in all 64 cases. With the coil replaced by the ADM's
auxiliary grid, the cuNIBS score reproduced the ADM's median error for both coils, so the error
comes from the coil approximation and not from either FEM solution.

\begin{figure}[H]
  \centering
  \includegraphics{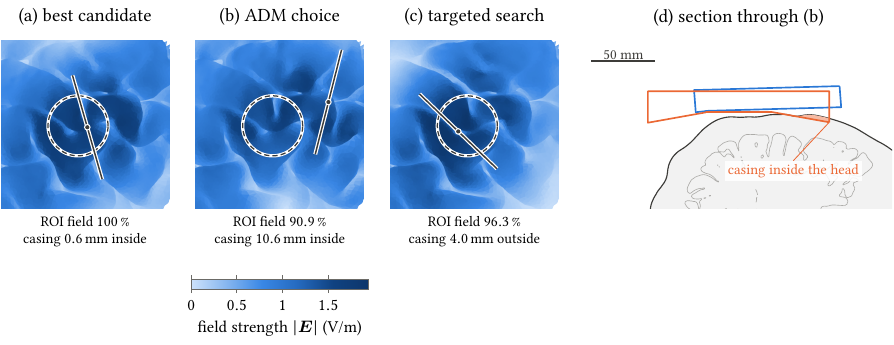}
  \caption{Field strength on the cortex for three placements of the C-B70 at one target under C3, viewed
    along the coil axis. \textbf{(a)} The best of the 540 fixed-offset candidates of the SimNIBS
    auxiliary dipole method (ADM), ranked by forward FEM. \textbf{(b)} The candidate the ADM
    selected. \textbf{(c)} The resting placement returned by the targeted search. Labels give
    each placement's ROI field relative to (a) and its casing distance from the scalp. The
    dashed circle is the ROI and the line the coil's wing axis. \textbf{(d)} Section through the
    head for the placement in (b), with its casing in orange, filled inside the head, and the
    casing of (c) in blue.}
  \label{fig:adm-fields}
\end{figure}

\Cref{fig:adm-fields} shows one case, the C-B70 on the reference head at C3. Of the 540 candidates,
330 put the casing inside the scalp. The candidate the ADM selected lay $10.6\,\mathrm{mm}$ inside
it and gave up $9.1\%$ of the ROI field. The targeted search kept the casing $4\,\mathrm{mm}$ clear
and reached $96\%$ of the ROI field of the best candidate, whose casing lay just inside the scalp.

\begin{table}[H]
  \centering
  \caption{Accuracy of the reciprocity score against forward FEM at the 540 fixed-offset candidates of the
    SimNIBS ADM, for 8 subjects at four targets. The third row for each coil replaces the coil in the
    cuNIBS score by the ADM's $17\times17\times2$ auxiliary-dipole grid. Error is the median over a
    pair's candidates, relative to the best forward ROI field, and loss is the ROI field given up
    by the selected candidate; both are medians over the 32 pairs.}
  \vspace{10pt}
  \label{tab:adm-crosscode}
  \begin{tabular}{lllll}
    \toprule
    Coil & Score & Error & Loss & Best candidate selected \\
    \midrule
    \multirow{3}{*}{MagVenture C-B70} & cuNIBS             & $3.2\times10^{-6}$ & $0$ & 32 of 32 \\
                                      & SimNIBS ADM        & $15.6\%$ & $1.8\%$ & 3 of 32 \\
                                      & cuNIBS, ADM coil   & $15.6\%$ & $2.6\%$ & 0 of 32 \\
    \addlinespace
    \multirow{3}{*}{MagStim D70}      & cuNIBS             & $4.0\times10^{-6}$ & $0$ & 32 of 32 \\
                                      & SimNIBS ADM        & $1.42\%$ & $0$ & 32 of 32 \\
                                      & cuNIBS, ADM coil   & $1.42\%$ & $0$ & 32 of 32 \\
    \bottomrule
  \end{tabular}
\end{table}

\subsection{Conductivity uncertainty in the cohort}
\label{sec:results:uq}

\begin{figure}[H]
  \centering
  \includegraphics{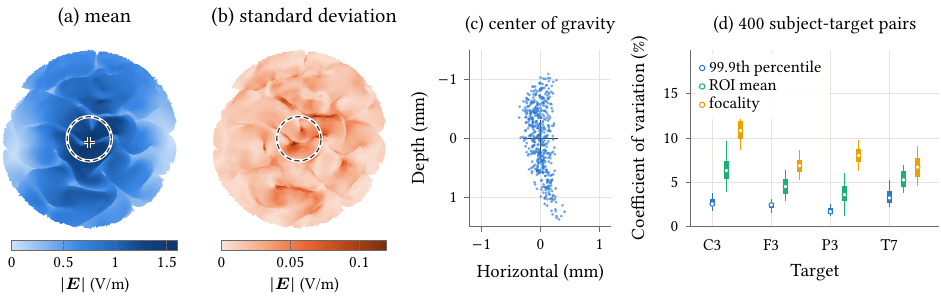}
  \caption{Conductivity uncertainty over 500 draws from the tissue conductivity prior, for the C-B70
    resting at C3 on one head. \textbf{(a)} Mean and \textbf{(b)} standard deviation of the
    field strength on the cortex, viewed along the coil axis. The dashed circle is the ROI and
    the cross the mean center of gravity. \textbf{(c)} Each draw's center of gravity relative to
    the mean, across and along the coil axis. \textbf{(d)} Coefficients of variation of the
    $99.9$th percentile, the ROI mean and focality over the 100 subjects at each target: median
    (dot), quartiles (thick bar) and 5th to 95th percentiles (thin bar).}
  \label{fig:uq-maps}
\end{figure}

Conductivity uncertainty changed the focality of the field more than its strength. Over the 400
subject-target pairs, the median coefficient of variation was $2.5\%$ for the $99.9$th percentile,
$4.9\%$ for the ROI mean and $7.7\%$ for focality (\cref{fig:uq-maps}).

Gray matter was the tissue that mattered most for field strength. Its conductivity alone explained
most of the variance of the $99.9$th percentile (first-order Sobol index $0.90$), and interactions
between tissues explained $1.1\%$ of it, so the tissues can be ranked one at a time. Focality
depended more on the white-matter conductivity ($0.55$) than on that of gray matter ($0.44$).

Saturnino et al.\ report the same analysis for one head \cite{saturnino2019conductivity}. The
$98$th percentile that they report varied by a median of $4.7\%$ here against their $5.6\%$, and
gray and white matter together explained $99\%$ of its variance. For the ROI mean the indices of
gray and white matter were $0.83$ and $0.16$, against their $0.75$ and $0.23$.

The location of the stimulated volume was stable. Its center of gravity varied by a
root-mean-square distance of $0.60\,\mathrm{mm}$ (median over pairs), comparable to the precision
of a navigated coil. No draw's center lay more than $3.9\,\mathrm{mm}$ from the mean center of its
pair. On the reference head at C3, the center moved mostly in depth along the coil axis, with a
standard deviation of $0.56\,\mathrm{mm}$ against $0.13$ to $0.17\,\mathrm{mm}$ across it.

The uncertainty differed between subjects and targets. Each coefficient of variation spanned a
factor of two to three between the 5th and 95th percentiles of the pairs, and a subject's value at
one target did not predict its value at another (Appendix~\ref{app:uq}).

At a given target, the conductivity uncertainty of a subject was small beside the differences
between subjects for the $99.9$th percentile, at $2$ to $8\%$ of the total variance over the
cohort. For the ROI mean it was $20$ to $58\%$ and for focality $23$ to $50\%$. Differences between
subjects in the $99.9$th percentile therefore exceed its conductivity uncertainty, whereas a
difference in ROI mean or focality between two subjects is often within the uncertainty of each.

All 200\,000 cohort draws converged with the solver built once per head, and solving 500 draws to a
tolerance of $10^{-9}$ changed each draw's ROI mean by at most $1.6\times10^{-6}$
(Appendix~\ref{app:uq}).

\section{Discussion}
\label{sec:discussion}

cuNIBS makes the full-volume FEM field cheap enough that a coil search, a per-subject uncertainty
analysis or a cohort study can use it directly, and it restricts every planned coil placement to
one the casing can reach. Its element fields differ from those of SimNIBS far less than the effect
of mesh resolution, so a study can move to it without a change in the fields it reports.

\subsection{Coil placement in practice}
\label{sec:discussion:placement}

A coil search over fixed-offset placements proposes placements an operator cannot make and
overstates their dose. Over the cohort the casing lay inside the head for every coil in some heads
and for two thirds of the placements of coils shaped to the head. For the bent C-B70 these
placements reported a median of $27\%$ more field in the target than the coil delivers at rest. A
search over fixed offsets returned such a placement in more than half of the cases. We recommend
checking the casing clearance of any planned placement before it is used, whether it comes from a
search or is set by hand, which in cuNIBS takes under a millisecond. The clearance itself matters as
well. Each millimeter between casing and scalp lowered the ROI field by $4$ to $5\%$, so it should
be set to the thickness of hair or cap measured on the subject.

The targeted search avoids these placements by searching only where the coil rests. The flexible
optimization of SimNIBS also returns attainable placements, and it handles deformable coils and
objectives that are not linear in the field, which the targeted search does not
\cite{worbs2025deformable}. It keeps the coil off the head by a penalty and not by a constraint,
and its placements settled at a median clearance of $3.3\,\mathrm{mm}$ where $4\,\mathrm{mm}$ was
set. For a rigid coil and the ROI field, the targeted search reached the higher value at equal
clearance in every case, in tens of milliseconds against about eight minutes. Objectives such as
the peak or focality cannot be written through a few adjoint solutions. They need a forward
solution per candidate, which a coil search provides at $4.9\,\mathrm{ms}$ each.

For a flat coil, the tilt that was held matters more than the placement model
(\cref{sec:results:placement}). The resting placement guarantees that a planned placement can be
made; it does not predict the tilt an operator holds. A study that records its coil placements can
solve every one of them, at milliseconds each, and report the field that was delivered.

The auxiliary-dipole approximation was accurate for the flat coil and not for the bent one. Gomez et
al.\ reported errors below $0.5\%$ with the same number of auxiliary dipoles for a flat Magstim
figure-8 model \cite{gomez2021adm}. Every dipole moment of the D70 model is parallel to the coil
axis, whereas the wings of the C-B70 are bent toward the head. The error for the bent coil had the
same size on every head and target, and over the candidates clear of the scalp. It therefore comes
from the coil's shape and not from the head or the placement. Scoring at the coil's own dipoles
removes this dependence on coil shape.

\subsection{Dosing and uncertainty for each subject}
\label{sec:discussion:uq}

Saturnino et al.\ estimated the TMS conductivity response of one head with a polynomial chaos
expansion built from 58 FEM solutions \cite{saturnino2019conductivity}, about $14\,\mathrm{min}$ at
the SimNIBS time per solution measured here. A 500-draw cuNIBS analysis took $1.2\,\mathrm{s}$, so
the analysis can run for every subject and target of a study, and the draws give the distribution
of every reported quantity directly. Over 100 heads the tissue ranking and the size of the spread
agree with what they found on one (\cref{sec:results:uq}).

Conductivity uncertainty has to be computed for each subject and target. It spanned a factor of two
to three between subject-target pairs, and a subject's value at one target did not predict its value
at another. For the ROI mean and for focality it was also comparable to the differences between
subjects, so a group study that compares either quantity should report the uncertainty beside the
group difference. A study that reports the $99.9$th percentile carries the least conductivity
uncertainty, and one that reports focality about three times more.

A dose set from the modeled field at the target carries both effects reported here: a median
coefficient of variation of $4.9\%$ in the ROI mean from conductivity, and $4$ to $5\%$ in the ROI
field for each millimeter by which the true clearance differs from the modeled one.

\subsection{Navigation, cohorts and learned predictors}
\label{sec:discussion:loops}

A single placement took $17\,\mathrm{ms}$ after setup, within the 30 to $60\,\mathrm{ms}$ frame
budget of interactive display \cite{makaroff2023direct}. The cost of a coil search applies equally
to training sets for learned field predictors. Berger et al.\ trained on about $1.57$ million
SimNIBS solutions for the same 100 subjects \cite{berger2025deep}, which at $4.9\,\mathrm{ms}$ each
would take about $2.1\,\mathrm{h}$ on one RTX 5070 Ti.

\subsection{Relation to other fast methods}
\label{sec:discussion:methods}

\Cref{tab:methods} sets cuNIBS against published methods for repeated field evaluation. The other
methods reach their cost per placement by fixing the head, the conductivities or the output region in
a precomputation of minutes to days; cuNIBS keeps the full-volume FEM solution after a setup of under
one second. The closest is the pre-factorized solver of Cao et al.\ \cite{cao2025fast}. Its cost
per placement has a floor at the back-substitution of the factorization, which an ROI-only output
does not remove, and the factorization fixes the conductivities, so each conductivity draw pays a new
one. It takes one placement per call; one at a time, cuNIBS was 19 times faster rather than 66.
The FMM-LU solver of Makaroff et al.\ factorizes a boundary element system in the same way
\cite{makaroff2023direct}, and keeping the solver in memory between placements would apply to it as
well. cuNIBS keeps a multigrid hierarchy instead of factors, in half and single precision as other
GPU multigrid solvers do \cite{kronbichler2019multigrid, tsai2023threeprecision,
mccormick2021mixed}. The hierarchy built at the mean of the prior preconditioned every conductivity
draw we sampled.

\begin{table}[H]
  \centering
  \caption{Methods for repeated TMS field evaluation on one head model. Values are as reported by their
    authors, except the pre-factorized FEM row (ROI output) and cuNIBS, which were measured
    here; Cao et al.\ report $695\,\mathrm{ms}$ per update and a $173\,\mathrm{s}$ startup on a
    laptop CPU \cite{cao2025fast}. Precompute is the per-head work before the first fast
    evaluation, excluding segmentation and meshing, and the last column lists what it fixes
    besides the head mesh.}
  \vspace{10pt}
  \label{tab:methods}
  \small
  \begin{tabular}{@{}lllll@{}}
    \toprule
    Method & Per placement & Precompute & Output & Fixed by precompute \\
    \midrule
    FEM modes \cite{hasan2025realtime}            & $2.2\,\mathrm{ms}$ & 34--38\,h  & cortical surface & conductivity, region \\
    ACA-ADM \cite{wang2023acaadm}                 & 6.6--$8.5\,\mathrm{ms}$ & 14--19\,h & brain & conductivity \\
    Stimulation profile \cite{daneshzand2021msp}  & about $100\,\mathrm{ms}$ & 3--18\,h & cortex & conductivity \\
    Learned predictors \cite{xu2021deep, berger2025deep} & 0.24--$0.8\,\mathrm{s}$ & $10^5$--$10^6$ FEM solves & volume & training distribution \\
    Pre-factorized FEM \cite{cao2025fast}         & $0.29\,\mathrm{s}$ & $31\,\mathrm{s}$ & ROI & conductivity \\
    FMM-LU BEM \cite{makaroff2023direct}           & 2.4--$3.0\,\mathrm{s}$ & 40--70\,min, 30--50\,GB & $2\times10^5$ points & conductivity \\
    cuNIBS                                         & $17\,\mathrm{ms}$ & $0.37\,\mathrm{s}$ & volume & -- \\
    \bottomrule
  \end{tabular}
\end{table}

\subsection{Limitations}
\label{sec:discussion:limitations}

cuNIBS takes one isotropic conductivity per tissue and does not read conductivity tensors. The
solver does not depend on isotropy: with white-matter tensors of anisotropy ratio up to 10 on the
reference head, it converged in 17 to 21 iterations against 17 to 21
(Appendix~\ref{app:solver}). Field recovery requires isotropy, so in anisotropic white matter the
element field would be reported.

The uncertainty analysis treats tissue conductivities as independent, with the distributions of
Saturnino et al.\ \cite{saturnino2019conductivity}. A user with a different prior supplies the
draws. Each subject is also analyzed on its own. If subjects share the same unknown conductivities,
the uncertainty shifts them together and affects comparisons between them less.

cuNIBS solves the same model as SimNIBS and shares its limits. It uses first-order tetrahedral
elements, so its fields carry the same discretization error. A finer mesh reduces it, at a cost per
placement that grows in proportion to mesh size. The validation is against analytic solutions and
SimNIBS, not against in vivo field measurements.

Coil casings are rigid. Coils that deform to the head and placements that compress the scalp are
outside the resting model. The clearance is measured to the segmented scalp, so hair and an EEG cap
enter through the clearance the user sets.

The comparison with held placements uses one subject, one flat coil and a protocol that varies the
orientation by design. It shows the size of the effect of orientation, not how often it occurs in
routine sessions.

\section{Conclusion}
\label{sec:conclusion}

cuNIBS returns the full-volume FEM field of a TMS coil placement in $4.9\,\mathrm{ms}$ in a coil
search on one consumer GPU, after $0.37\,\mathrm{s}$ of setup per head. Its fields differ from
those of SimNIBS 330 times less than the effect of mesh resolution. It places coils where their
casing rests on the scalp. Placement at a fixed offset along the scalp normal put the
casing inside the head for two thirds of the placements of coils shaped to the head. Its targeted
search returns the best placement at rest in tens of milliseconds, with scores that match forward FEM. A 500-draw conductivity uncertainty
analysis takes $1.2\,\mathrm{s}$ per subject and target, about 700 times less than the
$14\,\mathrm{min}$ of SimNIBS solutions behind the polynomial chaos expansion of Saturnino et al.\
\cite{saturnino2019conductivity}. We recommend checking the casing clearance of every planned
placement and reporting the conductivity uncertainty of each subject and target. At this cost the
FEM solution can replace the surrogates that coil searches and cohort studies now rely on.

\section*{Acknowledgements}

We acknowledge NSF Major Research Instrumentation Award \#2316003 for supporting access to GPU
infrastructure used to run the electric-field simulations and associated computational analyses
reported here. Computing resources were provided by the High Performance Research Computing (HPRC)
core facility at Virginia Commonwealth University (\url{https://hprc.vcu.edu}). We thank the Human
Connectome Project for the structural data underlying the head models. The Young
Adult data were provided by the WU-Minn Consortium (Principal Investigators: David Van Essen and
Kamil Ugurbil; 1U54MH091657), funded by the 16 NIH Institutes and Centers that support the NIH
Blueprint for Neuroscience Research and by the McDonnell Center for Systems Neuroscience at
Washington University. We thank Berger et al.\ for selecting the 100 subjects and distributing their scans
\cite{berger2025dataset}.

\section*{Author contributions}

Sriman Achanta designed the study, developed the software, performed the analyses and validation,
prepared the figures, and wrote the manuscript. Sergey N Makaroff reviewed the manuscript. Ravi L
Hadimani reviewed the manuscript and provided funding.

\section*{Code availability}

cuNIBS is released under the GPL-3.0 license at \url{https://github.com/vcubiomag/cunibs} as a
Python package with CUDA kernels. It reads the Gmsh meshes written by CHARM \cite{puonti2020charm},
includes the 25 coil models of Drakaki et al.\ \cite{drakaki2022coils}, and accepts user-supplied
meshes and coils. It runs on NVIDIA GPUs: a $4.8$M-tetrahedron head model needs $3.1\,\mathrm{GiB}$
of GPU memory, and memory grows about linearly with mesh size (Appendix~\ref{app:cost}).
Every reported value was measured with cuNIBS v0.7.0, and the benchmark suite in the same
release regenerates every figure and table from the released head models, following the
guidance of Pelot et al.\ \cite{pelot2025sharing}.

\section*{Data availability}

The 100 head models and the resolution ladder used here are openly available under CC BY 4.0
\cite{achanta2026heads}, as HDF5 files that cuNIBS reads directly. They were built from the scans
distributed by Berger et al.\ under CC BY 4.0 \cite{berger2025dataset}, which come from the Human
Connectome Project Young Adult release \cite{vanessen2013hcp}; per-subject identifiers are included.
Coil models are the published database of Drakaki et al.\ \cite{drakaki2022coils}, and the
comparison code is SimNIBS 4.6 \cite{saturnino2019simnibs}, used unmodified through a pinned
environment included with the benchmark suite.

\section*{Ethics}

This work is a computational analysis of existing, de-identified structural MRI from the Human
Connectome Project, used under its data use terms. The original acquisitions were approved by the
institutional review boards responsible for that study, with informed consent from all participants.

\section*{Conflicts of interest}
R.L.H. has two granted patents on transcranial magnetic stimulation coils (US10792508B2 and US11547867B2),
one granted patent on an anatomically accurate brain phantom for neuromodulation (US11373552B2), two pending
patent applications on TMS coils (US20220241605A1 and US20170120065A1), and two submitted patent applications,
one on a TMS stimulator (63/334,767) and one on an animal anatomically accurate brain phantom for neuromodulation (63/217,972).
R.L.H. is also a stakeholder in RAM Phantoms LLC, a Virginia Commonwealth University spin-off company.
The remaining authors declare no competing interests.

\clearpage

\printbibliography

\clearpage
\appendix
\counterwithin{table}{section}
\counterwithin{figure}{section}
\renewcommand{\thetable}{\thesection\arabic{table}}
\renewcommand{\thefigure}{\thesection\arabic{figure}}
\section{Discretization and solver}
\label{app:solver}

\subsection{Discretization and source term}

The pure Neumann problem of \cref{eq:pde} determines the potential up to a constant, on which the
field does not depend. The stiffness matrix $\bm{K}$ is therefore singular. We solved the singular
system directly, without grounding a node, after removing the mean of the load vector
\cite{bochev2005neumann}. For tetrahedron $e$ with volume $V_e$, conductivity $\sigma_e$ and basis
gradients $g_{e,i} = \nabla \varphi_{a(e,i)}|_e$ at its corners $i = 0, \ldots, 3$,
\begin{equation}
K_{ab} = \sum_{e} \sigma_e V_e \, g_{e,i} \cdot g_{e,j},
  \qquad
b_a = - \sum_{(e,i)\,:\,a(e,i)=a} \sigma_e V_e \,
        \left. \frac{\partial \bm{A}}{\partial t} \right|_e \cdot g_{e,i} ,
  \label{eq:assembly}
\end{equation}
where $a = a(e,i)$ and $b = a(e,j)$. For dipoles with moments $\bm{m}_j$ at positions $\bm{s}_j$,
\begin{equation}
  \frac{\partial \bm{A}}{\partial t}(\bm{r})
= \frac{\mu_0}{4\pi} \frac{\mathrm{d}I}{\mathrm{d}t}
    \sum_j \frac{\bm{m}_j \times (\bm{r} - \bm{s}_j)}{\lVert \bm{r} - \bm{s}_j \rVert^3} ,
  \label{eq:dadt}
\end{equation}
evaluated at the mesh nodes by direct summation. Each element takes the mean of its four nodal
values.

\subsection{Preconditioned conjugate-gradient solver}

The preconditioner is one V-cycle of smoothed-aggregation algebraic multigrid \cite{vanek1996amg},
with the aggregates of each level grown around a distance-two maximal independent set of its nodes
\cite{bell2012exposing}. The smoother is a degree-two Chebyshev polynomial in $\bm{D}^{-1}\bm{K}$,
where $\bm{D}$ is the $\ell_1$ diagonal, $d_i = \sum_j \lvert k_{ij} \rvert$
\cite{baker2011smoothers}. This choice bounds the spectral radius of $\bm{D}^{-1}\bm{K}$ by one, so
the smoother needs no eigenvalue estimate. The coarsest level, with at most 4096 unknowns, is solved
directly.

The V-cycle and the CG work vectors can use half and single precision because the rows of $\bm{K}$
sum to zero, which allows the matrix to be applied to differences of the potential,
\begin{equation}
  (\bm{K}\bm{p})_i = \sum_{j \ne i} k_{ij} \, (p_j - p_i) .
  \label{eq:diffform}
\end{equation}
Rounding then scales with the variation of the potential between neighboring nodes and not with its
magnitude. Iteration stops when the residual $\bm{r} = \bm{b} - \bm{K}\bm{x}$, computed in double
precision, satisfies $\lVert \bm{r} \rVert_2 / \lVert \bm{b} \rVert_2 \le 10^{-5}$. A
reduced-precision preconditioner is slightly nonlinear, which flexible CG accommodates
\cite{notay2000flexible}. Standard CG was sufficient: it converged in all 408 cohort and ladder
solutions, in 11 to 30 iterations.

Placements solved together share the matrix and the preconditioner, but each is an independent CG
iteration with its own convergence test. This differs from block CG \cite{oleary1980block}, which
couples the right-hand sides, and it is why a placement returns the same bits alone or in any batch.

\subsection{Anisotropic white matter}

To test whether the solver depends on isotropy, we gave each white-matter element of the reference
head a volume-normalized tensor with eigenvalues $\sigma (r^{2/3}, r^{-1/3}, r^{-1/3})$, whose
geometric mean is the isotropic $\sigma$. Fiber directions were either the same in every element or
random per element, which is rougher than any diffusion-derived field. We assembled the stiffness
matrix outside cuNIBS and solved it with the cuNIBS solver at the four targets. Assembled
isotropically, it reproduced the cuNIBS solution to an RDM of $1.6\times10^{-5}$. For anisotropy
ratios $r$ of 2, 5 and 10, every solve converged, in 17 to 21 iterations against 17 to 21
isotropic.

\subsection{Layered sphere}

The field a coil induces in a spherically symmetric conductor is known in closed form and does not
depend on the conductivities of the layers \cite{heller1992brain}. We meshed a ball of three
concentric shells with outer radii of 55, 70 and $85\,\mathrm{mm}$, labeled gray matter, compact
bone and scalp, at four resolutions from 4160 to $2.23$M tetrahedra (mean edge 18.5 to
$2.2\,\mathrm{mm}$). The C-B70 rested over the pole with a clearance of $10\,\mathrm{mm}$, and
SimNIBS solved the same meshes and placement with a direct solver. The error, the volume-weighted
relative $L^2$ difference between the element field and the exact field over the whole ball, was
$11\%$, $6.6\%$, $2.9\%$ and $1.3\%$ from the coarsest to the finest mesh. It was the same to three
digits for both codes and fell with the mean edge length at order $1.04$.

\section{Resting placement and targeted search}
\label{app:placement}

\subsection{Resting placement}

The height at which a tilted coil comes to rest is read from a contact map. On a $1\,\mathrm{mm}$
lattice across the press axis, the map stores the greatest height along the axis that lies within
$d$ of the scalp. It is exact at the lattice nodes and in error by at most $31\,\mathrm{\mu m}$
between them at $d = 4\,\mathrm{mm}$. The coil is lowered until the first of its casing points,
sampled at most $1.5\,\mathrm{mm}$ apart, meets the map. The tilt at which it sits lowest is found
on a $1^\circ$ grid and refined around the two lowest local minima. The clearance is then measured
between the triangles of the casing and of the scalp, and a placement that falls short of $d$ is
moved out by the shortest translation that clears. A resting placement took $1.9$ to
$2.6\,\mathrm{ms}$ over five coils from flat to double cone.

\Cref{tab:rigid} lists how often and how far fixed-offset placements entered the scalp. The excess
of their ROI field over that of the resting placement rose from a median of $8.5\%$ at depths up to
$1.3\,\mathrm{mm}$ to $18\%$ between $1.3$ and $3\,\mathrm{mm}$, $29\%$ between 3 and
$10\,\mathrm{mm}$ and $43\%$ beyond. With the casing inside the head, coil dipoles can lie within
about $1\,\mathrm{mm}$ of a mesh node, where the coil field is not resolved. This does not explain
the excess. At depths up to $1.3\,\mathrm{mm}$ its median was $8.3\%$ at the sites without such a
dipole and $8.9\%$ at the sites with one.

\begin{table}[H]
  \centering
  \caption{Fixed-offset placements $4\,\mathrm{mm}$ out along the scalp normal whose casing entered
  the scalp, over 100 heads at four sites: the eight coils shaped to the head, and the range over
  the 17 flat coils. Depth is how far the coil must move out along its own axis to clear the
  scalp.}
  \vspace{10pt}
  \label{tab:rigid}
  \begin{tabular}{llll}
    \toprule
    Coil & Placements in the scalp & Median depth & Largest depth \\
    \midrule
    Deymed 120BFV              & 394 of 400 & $33.7\,\mathrm{mm}$ & $75.1\,\mathrm{mm}$ \\
    MagStim DCC                & 389 of 400 & $43.2\,\mathrm{mm}$ & $83.4\,\mathrm{mm}$ \\
    MagVenture Cool-D-B80      & 330 of 400 & $10.5\,\mathrm{mm}$ & $44.3\,\mathrm{mm}$ \\
    MagVenture MMC-140-II      & 318 of 400 & $10.2\,\mathrm{mm}$ & $30.8\,\mathrm{mm}$ \\
    MagVenture MST-Twin        & 285 of 400 & $6.3\,\mathrm{mm}$  & $24.9\,\mathrm{mm}$ \\
    MagVenture Cool-B70        & 190 of 400 & $4.8\,\mathrm{mm}$  & $25.0\,\mathrm{mm}$ \\
    MagVenture C-B70           & 122 of 400 & $5.7\,\mathrm{mm}$  & $22.3\,\mathrm{mm}$ \\
    MagVenture MC-B70          & 122 of 400 & $5.7\,\mathrm{mm}$  & $22.3\,\mathrm{mm}$ \\
    \addlinespace
    Flat coils (17)            & 23 to 38 of 400 & $0.8$ to $2.0\,\mathrm{mm}$ & $7.4$ to $9.1\,\mathrm{mm}$ \\
    \bottomrule
  \end{tabular}
\end{table}

\subsection{Reciprocity objective}

The adjoint potential solves $\bm{K} \bm{\lambda} = \bm{c}$ with $c_a = \sum_{e \in R} \alpha_e \,
\hat{\bm{e}} \cdot g_{e,i}$. It depends on the target and not on the coil. Substituting it into
\cref{eq:functional} gives $J = \sum_e \bm{w}_e \cdot (\partial \bm{A}/\partial t)|_e$ with
$\bm{w}_e = V_e \sigma_e \sum_i \lambda_{a(e,i)} g_{e,i}$, from which $\alpha_e \hat{\bm{e}}$ is
subtracted on $R$. Because an element's source term is the mean of its four nodal values, this
reduces exactly to a nodal weighting,
\begin{equation}
J = \sum_n \bm{W}_n \cdot \left. \frac{\partial \bm{A}}{\partial t} \right|_n,
  \qquad
  \bm{W}_n = \tfrac{1}{4} \sum_{e \ni n} \bm{w}_e ,
  \label{eq:nodal-collapse}
\end{equation}
and with \cref{eq:dadt} the objective takes the form of \cref{eq:reciprocity} with
\begin{equation}
  \bm{Q}(\bm{x}) = \frac{\mu_0}{4\pi}
    \sum_n \bm{W}_n \times \frac{\bm{x} - \bm{r}_n}{\lVert \bm{x} - \bm{r}_n \rVert^{3}} .
  \label{eq:qfield}
\end{equation}
$\bm{Q}$ is evaluated by a tree code \cite{barnes1986hierarchical}, which replaces a distant group of
nodes by equivalent sources at $5^3$ Chebyshev points \cite{fong2009blackbox}. A group is distant
when its radius is at most half its distance from the evaluation points.

\subsection{Search}

A candidate is the position of the coil center in the plane across the press axis through the scalp
point nearest the target, the handle angle, and two tilts about the coil's own axes, measured from
the mean scalp normal under the coil and capped at $20^\circ$. The search window holds the
placements whose hotspot, the maximum of the coil's primary field at a depth of $20\,\mathrm{mm}$,
lies within $80\,\mathrm{mm}$ of the press axis. A candidate whose center has no scalp beneath it
cannot rest and ranks last.

Lifting the coil lowers the objective, and a resting coil is held up by whichever contact point
meets the scalp first. Its objective is therefore the smallest of the values it would have if each
contact point alone held it off the scalp. The maxima of such a function are corners where several
contact points meet, which a gradient or a fitted quadratic does not describe. A covariance matrix
adaptation evolution strategy (CMA-ES) uses only the ranking of its candidates and adapts its
sampling to these corners \cite{hansen2001completely}. Twelve runs of 128 candidates per generation
start above the target at evenly spaced handle angles, with a standard deviation of a third of the
window radius. A run ends when its largest standard deviation falls below $0.5\,\mathrm{mm}$, with
angles expressed as the distance they move the coil's dipoles.

During the runs, 64 equivalent dipoles represent the coil. They are fitted to its vector potential
inside spheres of head size on which the coil rests, and $\bm{Q}$ is interpolated from a lattice that
is finest near the target. The search reads a contact map of $0.5\,\mathrm{mm}$ spacing and casing
points at most $0.75\,\mathrm{mm}$ apart, because a search for the maximum favors placements whose
resting height is underestimated. The best placements of all runs that score within $0.3\%$ of the leading
one are then checked for clearance and scored at the coil's own dipoles. The heavier search used for
comparison had 48 runs of 256 candidates and read the coil's own dipoles throughout.

\subsection{Search accuracy and cost}

\begin{figure}[H]
  \centering
  \includegraphics{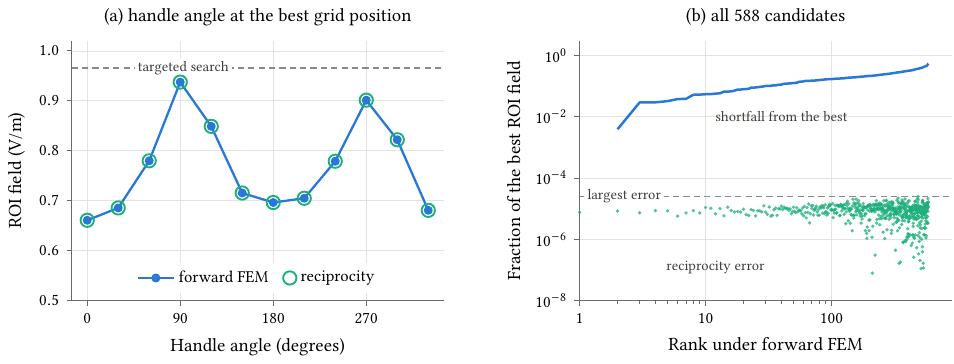}
  \caption{Reciprocity score against forward FEM for 588 untilted placements at rest at one target (49 positions and
    12 handle angles). \textbf{(a)} Objective against handle angle at the best position; the
    line is the forward ROI field of the placement the targeted search returned. \textbf{(b)}
    For each placement, its shortfall from the best forward ROI field and the error of its
    reciprocity score, both relative to the best forward ROI field.}
  \label{fig:adm-decision}
\end{figure}

On the grid of 588 placements per case, the reciprocity score ranked the placements as
forward FEM did (Spearman correlation at least $0.9999997$) and erred by a median of
$3.7\times10^{-6}$ and at most $5.6\times10^{-5}$ of the best ROI field. \Cref{fig:adm-decision}
shows the C-B70 case with the largest median error. During the runs, the score from the equivalent
dipoles differed from the final one by a median of $0.047\%$ and at most $0.44\%$. The adjoint
solutions took about half the time of a search. In the comparison with the ADM, the cuNIBS score
with the auxiliary-dipole coil was within a median of $0.45\%$ (C-B70) and $0.003\%$ (D70) of the
SimNIBS values.

\begin{table}[H]
  \centering
  \caption{Targeted search on 8 subjects at four targets for each coil, scored by forward FEM. Gain is
    over the best of 588 untilted placements at rest on a grid. Shortfall is from a search with eight
    times the candidates that reads the coil's own dipoles, and across seeds from the best of five
    searches with different random seeds. The last column counts the cases in which a search over
    fixed-offset placements returned a placement inside the scalp.}
  \vspace{10pt}
  \label{tab:search}
  \small
  \begin{tabular}{@{}lllllll@{}}
    \toprule
    Coil & Gain over grid & \multicolumn{2}{l}{Shortfall from heavier search} & Across seeds & Tilt & Fixed-offset placement in scalp \\
    \cmidrule(lr){3-4}
         & median & median & largest & largest & median & \\
    \midrule
    MagStim D70      & $1.4\%$ & $0.004\%$ & $0.03\%$ & $0.03\%$ & $4.7^\circ$ & 9 of 32 \\
    MagVenture C-B70 & $1.5\%$ & $0.007\%$ & $0.04\%$ & $0.05\%$ & $3.0^\circ$ & 16 of 32 \\
    MagStim DCC      & $18\%$  & $0.010\%$ & $0.04\%$ & $0.08\%$ & $6.6^\circ$ & 32 of 32 \\
    \bottomrule
  \end{tabular}
\end{table}

\section{Computational cost}
\label{app:cost}

\subsection{Hardware, software and baselines}

cuNIBS v0.7.0 was built with CUDA 13.5 and run with Python 3.14 and CuPy 14.2 on Linux (kernel
7.3.9). \Cref{tab:hardware} lists the devices. Each cuNIBS time is the median over repeated calls
(200 for a single placement, five for a coil search of 64 placements and for a 500-draw analysis)
in the median of three runs of the benchmark.

\begin{table}[H]
  \centering
  \caption{Hardware and what each device ran.}
  \vspace{10pt}
  \label{tab:hardware}
  \small
  \begin{tabular}{@{}lll@{}}
    \toprule
    Device & Host & Used for \\
    \midrule
    NVIDIA RTX 5070 Ti, $16\,\mathrm{GiB}$ & workstation & cuNIBS timings \\
    AMD Ryzen 9 9950X3D, 16 cores           & workstation & SimNIBS solve and pre-factorized timings \\
    NVIDIA H100 SXM, $80\,\mathrm{GB}$      & cluster     & cohort analyses, cross-GPU comparison, mesh scaling \\
    NVIDIA A100 PCIe, $40\,\mathrm{GB}$     & cluster     & cross-GPU comparison \\
    AMD EPYC 9534, 16 cores                 & cluster     & SimNIBS ADM search, flexible optimization, accuracy against cost (\cref{fig:accuracy}), cohort rate \\
    AMD EPYC 7713, 16 cores                 & cluster     & SimNIBS flexible optimization \\
    \bottomrule
  \end{tabular}
\end{table}

The standard SimNIBS baselines were its four linear-solver backends (\texttt{hypre}, PARDISO, MUMPS
and PETSc-PARDISO) at 1 to 32 threads. The fastest was \texttt{hypre} at eight threads for one
placement on a new head and PETSc-PARDISO at one thread for repeated placements. The pre-factorized
solver factorizes the stiffness matrix once with PARDISO, samples the coil's
$\partial\bm{A}/\partial t$ once on the $3\,\mathrm{mm}$ grid defined in the coil file and
interpolates it for each placement. We timed it with two outputs, the field strength in every
tetrahedron, which is what cuNIBS returns, and the field strength in the ROI only. It was fastest at
16 threads.

\subsection{Stage costs}

\Cref{tab:cost} lists the cost of each stage. Field recovery accounted for $0.86\,\mathrm{ms}$ of a
placement solved alone. Across the 25 database coils, with 824 to 2495 dipoles, a placement solved
alone took $14$ to $17\,\mathrm{ms}$. About half of the time to a first field on a new head was
one-time initialization of the GPU libraries, and each further head in the same process took
$0.26\,\mathrm{s}$ to its first field.

The pre-factorized solver took $0.32\,\mathrm{s}$ per placement for the full-volume field, of which
$0.23\,\mathrm{s}$ was the back-substitution, and $0.29\,\mathrm{s}$ for the ROI alone. Its coil
sampling changed the gray-matter field by a relative $L^2$ difference of $6.4\times10^{-4}$ from
direct dipole evaluation. With the coil evaluated directly, a placement took $1.9\,\mathrm{s}$.

\begin{table}[H]
  \centering
  \captionsetup{format=plain,justification=justified,singlelinecheck=false}
  \caption{Median cost of each stage on the $4.80$M-element reference head, cuNIBS on the RTX
  5070 Ti and SimNIBS 4.6 on the Ryzen 9 9950X3D of the same workstation. ``Reused across'' gives
  the scope over which a stage's result is kept. Italic rows are complete tasks. The two speedup
  columns are against the fastest standard SimNIBS configuration and against its pre-factorized
  solver \cite{cao2025fast}, both returning the full-volume field.}
  \vspace{10pt}
  \label{tab:cost}
  \small
  \begin{tabular}{@{}lllll@{}}
    \toprule
    Work & Time & Reused across & \multicolumn{2}{l}{Speedup over SimNIBS} \\
    \cmidrule(l){4-5}
         &      &               & standard & pre-factorized \\
    \midrule
    \multicolumn{5}{@{}l}{\emph{Forward solve}} \\
    \quad Mesh import                       & $32\,\mathrm{ms}$  & head      & $4.8\times$ & -- \\
    \quad Model and solver setup            & $310\,\mathrm{ms}$ & head      & $37\times$  & -- \\
    \quad Recovery operator                 & $29\,\mathrm{ms}$  & head      & --\rlap{$^{a}$} & -- \\
    \quad Coil setup                        & $1.8\,\mathrm{ms}$ & coil      & $2.0\times$ & -- \\
    \quad Placement, one at a time          & $17\,\mathrm{ms}$  & placement & $530\times$ & $19\times$ \\
    \quad Placement in a coil search        & $4.9\,\mathrm{ms}$ & placement & $1870\times$ & $66\times$ \\
    \quad \emph{One placement on a new head} & $0.51\,\mathrm{s}$ & head     & $54\times$  & $125\times$ \\
    \addlinespace
    \multicolumn{5}{@{}l}{\emph{Coil placement}} \\
    \quad Resting placement at a site        & $2.1\,\mathrm{ms}$ & placement & -- & -- \\
    \quad Clearance of a given placement     & $0.5\,\mathrm{ms}$ & placement & -- & -- \\
    \quad \emph{Targeted search}             & $28\,\mathrm{ms}$  & target    & -- & -- \\
    \addlinespace
    \multicolumn{5}{@{}l}{\emph{Conductivity uncertainty}} \\
    \quad Conductivity draw                 & $2.3\,\mathrm{ms}$ & draw      & $6220\times$ & $9850\times$ \\
    \quad \emph{$500$-draw analysis}        & $1.2\,\mathrm{s}$ & target    & $5910\times$ & -- \\
    \bottomrule
  \end{tabular}

  \vspace{4pt}
  \begin{minipage}{\linewidth}
    \footnotesize\raggedright
    $^{a}$SimNIBS recovers nodal values within each placement and builds no reusable recovery
    operator.
  \end{minipage}
\end{table}

\subsection{Accuracy against cost}

\begin{figure}[H]
  \centering
  \includegraphics{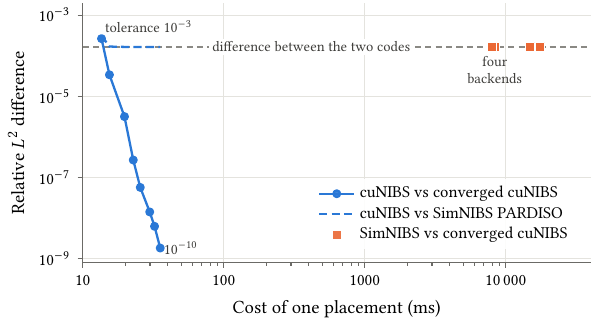}
  \caption{Difference from a converged solution against the time per placement, for one subject at C3.
    cuNIBS points are stopping tolerances from $10^{-3}$ to $10^{-10}$ on the RTX 5070 Ti;
    SimNIBS points are its four linear-solver backends in their fastest configuration on an AMD
    EPYC 9534 node.}
  \label{fig:accuracy}
\end{figure}

Every SimNIBS backend, the direct solvers included, differed from the converged cuNIBS field by the
same relative $L^2$ difference of $1.6\times10^{-4}$ (\cref{fig:accuracy}), so this difference does
not come from the linear solver. The two codes evaluate the coil field differently: SimNIBS sums the
coil's dipoles with a fast multipole method at a requested precision of $10^{-3}$, and cuNIBS sums
them directly. cuNIBS reached this level at a tolerance of $10^{-4}$, so its default tolerance of
$10^{-5}$ does not limit the agreement.

\subsection{Cohort processing rate}

One GPU processed $67\,000$ subject-target pairs per hour, or $0.21\,\mathrm{s}$ per head, including
reading the head from disk and setting it up. SimNIBS in its fastest configuration, 16
single-threaded PARDISO processes on a shared cluster node, processed 107 pairs per hour per
CPU core at $7.4\,\mathrm{GiB}$ per process. Matching one GPU would take about 630 such cores and
$4.6\,\mathrm{TiB}$ of memory.

\subsection{Scaling with mesh size and other GPUs}

\begin{figure}[H]
  \centering
  \includegraphics{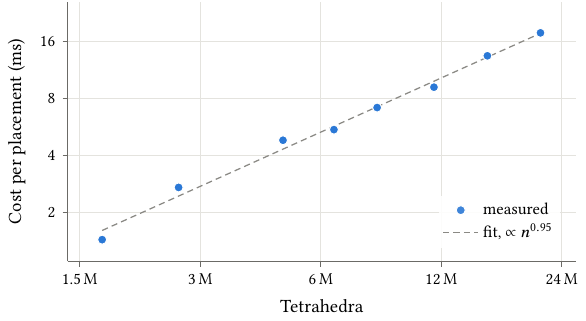}
  \caption{Time per additional coil placement in a coil search on the RTX 5070 Ti against the
  number of tetrahedra, for one subject remeshed at eight resolutions, with the coil
  placement fixed across meshes. The dashed line is a power-law fit
  with exponent $0.95$ ($r^2=0.991$).}
  \label{fig:scaling}
\end{figure}

On the subject remeshed at eight resolutions, the cost per placement in a coil search grew as
$n^{0.95}$ in the number of tetrahedra ($r^2 = 0.991$) on the RTX 5070 Ti, from
$1.4\,\mathrm{ms}$ at $1.71$M tetrahedra to $18\,\mathrm{ms}$ at $21.2$M (\cref{fig:scaling}). On
the H100 it grew as $n^{0.77}$ ($r^2 = 0.987$), from $1.1$ to $8.5\,\mathrm{ms}$. Peak device memory on the H100 was
$3.1\,\mathrm{GiB}$ at $4.8$M tetrahedra and $12.7\,\mathrm{GiB}$ at $21.2$M. A targeted search on the
H100 took a median of $25\,\mathrm{ms}$.

\section{Conductivity sampling}
\label{app:uq}

The initial guess for each draw is the Galerkin solution of $\bm{K}(\sigma)\bm{x} = \bm{b}(\sigma)$
over a basis formed from the solution at the prior mean, its first derivatives with respect to each
tissue conductivity, and the 8 largest of its second derivatives. The guess affects the number of
iterations and not the tolerance to which a draw is solved.

The Sobol indices of a reported quantity come from its polynomial chaos expansion in the tissue
conductivities \cite{sudret2008global}. The basis functions are products of Jacobi polynomials
orthonormal to each tissue's prior, and the coefficients are fitted to the draws by least squares.
The total degree is chosen for each quantity by leave-one-out error, among the degrees whose number
of terms is at most a third of the number of draws; 500 draws of six tissues give degree 3, with 84
terms. The variance of the expansion is the sum of its squared coefficients. A tissue's first-order
index is the share of the terms in that tissue alone, its total index is the share of every term that
contains it, and the interaction share is the part of the variance in terms of more than one tissue.
Intervals are the $2.5$th and $97.5$th percentiles over 1000 resamples of the draws.

\begin{figure}[H]
  \centering
  \includegraphics{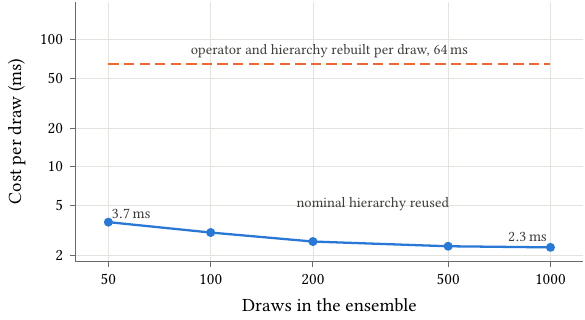}
  \caption{Time per conductivity draw against the number of draws on the reference head, with the multigrid
    hierarchy built once at the mean of the prior, and with the model and hierarchy rebuilt for
    each draw.}
  \label{fig:uq-cost}
\end{figure}

A draw took $2.3\,\mathrm{ms}$, against $64\,\mathrm{ms}$ when the operator and hierarchy were
rebuilt for each draw (\cref{fig:uq-cost}). No draw needed a hierarchy of its own, although the
largest conductivity contrast in a draw was 471 against 200 at the mean of the prior. Repeating 500
draws at a tolerance of $10^{-9}$ changed the ROI mean of each draw by at most $1.6\times10^{-6}$, its
$99.9$th percentile by at most $4.6\times10^{-6}$, and the center of gravity by at most
$2\,\mathrm{\mu m}$.

Over the 400 subject-target pairs, the coefficient of variation ranged from $1.0\%$ to $5.8\%$ for
the $99.9$th percentile, $0.9\%$ to $13\%$ for the ROI mean and $3.1\%$ to $15\%$ for focality. The
rank correlation of a subject's coefficient of variation between targets was $0.33$ for the
$99.9$th percentile and $0.07$ for focality. \Cref{tab:sobol} lists the Sobol indices of every
tissue. For the $99.9$th percentile the $95\%$ interval of the gray-matter index was $0.89$ to
$0.90$ and that of the interaction share $1.0$ to $1.3\%$. The expansion had a leave-one-out $R^2$ of
at least $0.98$ in every pair.

\begin{table}[H]
  \centering
  \caption{First-order Sobol indices of each tissue conductivity and the share of the variance in
    interactions between tissues, as medians over the 400 subject-target pairs.}
  \vspace{10pt}
  \label{tab:sobol}
  \small
  \begin{tabular}{@{}llllllll@{}}
    \toprule
    Quantity & Gray matter & White matter & CSF & Scalp & Compact bone & Spongy bone & Interactions \\
    \midrule
    $99.9$th percentile    & $0.895$ & $0.025$ & $0.053$ & $0.002$ & $0.006$ & $<0.001$ & $0.011$ \\
    $98$th percentile      & $0.819$ & $0.171$ & $0.003$ & $0.001$ & $0.001$ & $<0.001$ & $0.002$ \\
    ROI mean               & $0.827$ & $0.162$ & $0.006$ & $0.001$ & $0.002$ & $<0.001$ & $0.001$ \\
    Focality               & $0.435$ & $0.547$ & $0.008$ & $<0.001$ & $<0.001$ & $<0.001$ & $0.007$ \\
    \bottomrule
  \end{tabular}
\end{table}

To check that 500 draws resolve the interaction share, we drew 10\,000 conductivity sets for two
subjects at the four targets and fitted an expansion of degree 5 to all of them as the reference.
The draws were then cut into 20 ensembles of 500 and each was fitted as in the cohort. For the
$99.9$th percentile, the interaction share of every ensemble lay within $0.018$ of the reference,
and the $95\%$ interval covered the reference in a median of $95\%$ of the ensembles.

\end{document}